# Anomaly detection in tree-structured datasets for application in industrial automotive design for crashworthiness

Maximilian Neururer[1*], Georg Eichmueller[1]

[1] Volkswagen AG, Wolfsburg, Germany

*Corresponding author: Maximilian Neururer, maximilian.neururer@volkswagen.de

**Abstract**

The increasing requirements on vehicle crash safety have made virtual design methods an essential tool in automotive industry. These methods enable the generation of a large number of variants, while their comparison poses a major challenge for the engineer. There are already numerous approaches to support the evaluation of the simulation results using data-driven methods. The structure of industrial project work poses particular challenges for the methods used. This paper presents an incremental anomaly-detection framework designed to detect particularly interesting effects in the simulation results in an ongoing project. The method combines voxel-based discretization of simulation output with a principal component analysis-derived outlier metric that remains robust even in early project phases with limited reference data. The application is demonstrated on a side-pole impact data set. The results show that the method reliably distinguishes normal from outlying structural behavior in terms of nodal displacements and element failure taking into account the sequential order, in which the models are generated in project work.

**Keywords:** anomaly detection; crash simulation; principal component analysis; automotive crashworthiness; variant trees

**Nomenclature**

$x(q, t_i)$: voxel transformed solver output data per part $q$ and timestep $t_i$, arranged in a matrix $\underline{\underline{X}}$; $p$: number of analyzed models; $d$: number of voxels; $\hat{x}$: centered solver output data; $\gamma$: column wise inertia of the centered data matrix $\underline{\underline{\hat{X}}}$; $\Gamma$: total inertia of the centered data matrix $\underline{\underline{\hat{X}}}$; $w$: relative inertia of a voxel; $z$: principal component analysis (PCA) transformed solver output data $\hat{x}$; $\delta$: Euclidean distance in the PCA space; $OS$: outlier score of a variant; $t_{OS}$: outlier score threshold for anomaly detection

# 1 Introduction

Current vehicles need to meet a wide range of requirements in terms of safety, lightweight design, cost efficiency and manufacturability. Using computer-aided engineering (CAE) methods in a virtual development approach offers an efficient and swift way to fulfill these requirements. Especially in automotive design for crashworthiness Finite Element Analysis (FEA) simulations evolved to be an indispensable tool, which allows engineers to evaluate and compare a large number of design variants. Starting from a concept, engineers can optimize the vehicle structure by making local modifications and thus iteratively develop a final feasible design without waiting for prototypic parts being manufactured. To generate additional value from the extensive simulation data, data-driven methods are applied. Anomaly-detection and clustering algorithms enable a structured overview of large sets of simulation outcomes and form the basis for downstream analysis pipelines that derive engineering insights and reusable design knowledge. However, existing data-driven approaches typically treat the set of simulation results as a disjoint bundle and do not reflect the sequential structure in which such datasets are generated in industrial practice. Setting up each new model variant, an engineer deliberately selects a specific modification to the model, motivated by the expectation of achieving a targeted effect on the structural behavior. Disregarding this evolutionary structure discards essential information that could otherwise be leveraged for further downstream analyses, for example in the context of knowledge management.

# 2 Related work

Building on this motivation, numerous studies have explored data-driven techniques to categorize crash behavior and to detect noticeable changes in the crash simulation results automatically.

Further work targets the automated detection of atypical behavior. Kracker et al. [1], [2], [3] benchmarked several anomaly-detection techniques on voxelized crash data, including a principal component analysis (PCA) based distance, the k-nearest neighbor distance, stochastic outlier selection and the local outlier factor (LOF) to compute an outlier score. Results showed that LOF is the best performing method [1]. Bohn et al. [4] proposed a two-step framework to enable the identification of bifurcations and structure instabilities by clustering and nonlinear dimensionality reduction. The semi-automatic workflow should reduce the time spent by the engineer to analyze the results significantly. Garcke et al. [5] developed a method for comparing a large number of simulations based on nonlinear dimension reduction and tested the proposed approach on a dataset consisting of 243 simulations, enabling the categorization of different behavior groups in the deformation of the longitudinal member in a frontal crash. Complementing this, Steffes-Lai [6] and Garcke [7] proposed SimExplore, which uses Laplace-Beltrami spectral descriptors [8] to cluster entire simulations according to geometric similarity and to automatically categorize deviations (“exceptions”) in their global deformation characteristics.

Borsotto et al. [9] presented Eventdetection as a tool for the automatic identification of unknown crash deformation patterns in new simulation runs relative to predecessor simulations. The approach relies on a PCA based outlier score for each part and time step, supports local detection by splitting parts into fragments, and analyses additional result quantities such as strain, stress and failure. The same framework also enables the search for similar deformation patterns across simulations and time steps.

Beyond classification and anomaly detection, other contributions investigate causal relationships in crash simulation results based on clustering. Nikitin et al. [10] introduced correlation clustering as an efficient means to group strongly correlated structural components, enabling the spatial-temporal reconstruction of instability origins such as bifurcations. Mertler [11] extended this causal analysis to nonlinear relationships by proposing Difference Dimensionality Reduction (DDR), which enables correlations between variations in different structural components to be investigated.

The characteristic structure of development projects has not been considered yet in the development and testing of methods for data-driven processing of crash simulation results. In order to identify specific requirements and propose a suitable process chain, the following research questions are formulated and addressed in this paper:

- How crash simulation data with distinct design modifications can be analyzed with an anomaly detection algorithm in a way that explicitly considers the development sequence?

- What are the main challenges for the application in industrial project work?

# 3 Methodology

Clustering and anomaly detection can be viewed as related approaches. Anomaly detection produces a binary decision that separates normal from outlying behavior depending on the chosen parameters. Clustering, in contrast, separates the data into several behavioral groups, for example different buckling modes. The approach outlined in this paper focuses on an anomaly detection method, since a binary distinction is initially sufficient for the goal of developing a fully automated system.

The choice of a suitable anomaly detection algorithm depends on the structure of the analyzed simulation results and on the specific requirements of the application. During product development, the dataset grows continuously by adding the simulation results of new variants, which results in an inherent structure that is best represented by a variant tree, as illustrated in Figure 1. The sequences and branches must be considered in the analysis. For this reason, the anomaly detection is performed incrementally with growing reference data sets. Each newly added model variant (the candidate variant) is compared exclusively against the set of predecessors, referred to as path set here, e.g. candidate variant 1.1 is compared against the set of variant 0 and variant 1. Anomalies are always tagged to a specific candidate at its position in the variant tree. Following this strategy, an entire variant tree is effectively analyzed variant by variant along each sequence in an evolving manner.

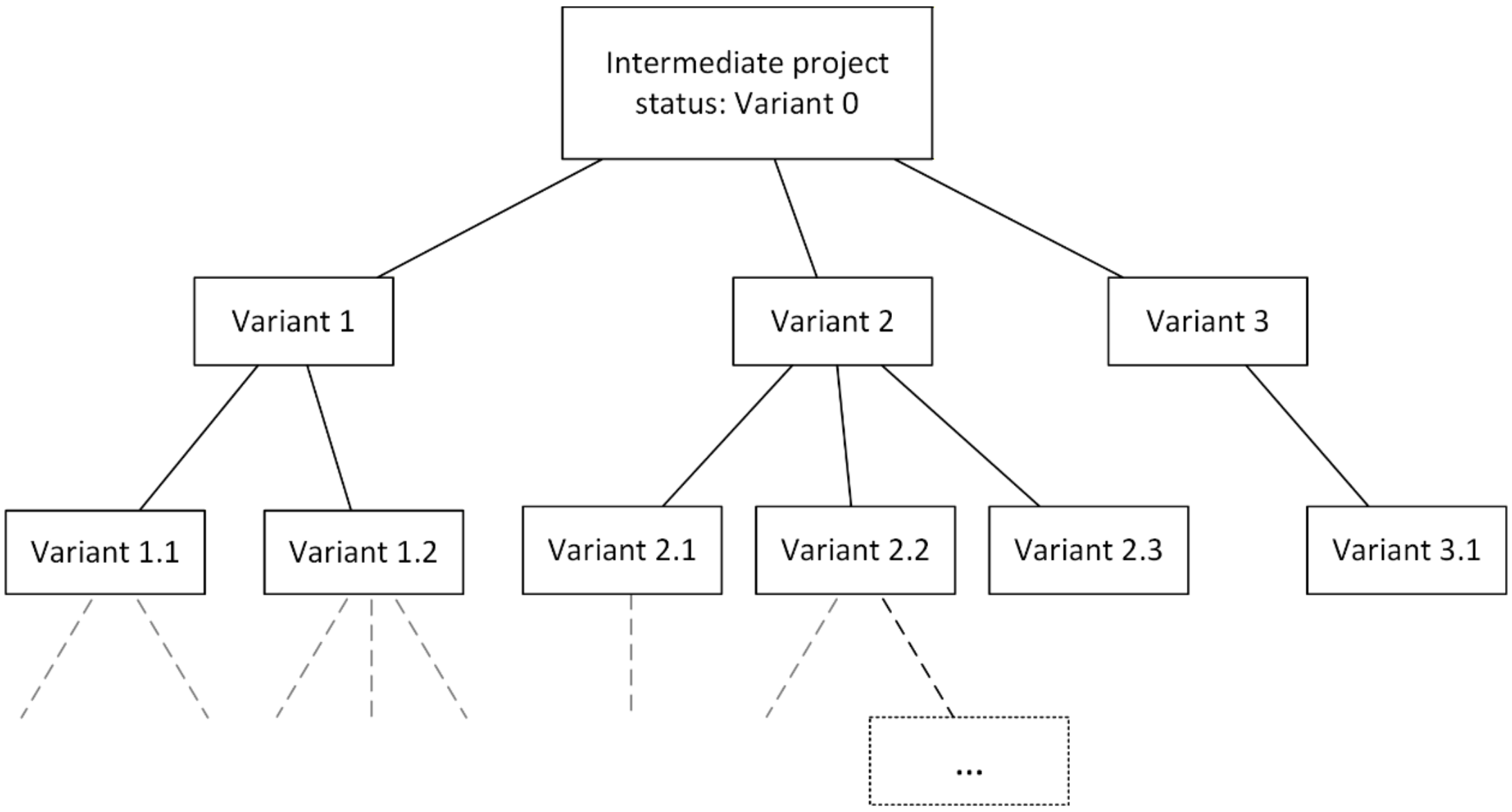

*Figure 1: Exemplary variant tree representing the typical structure of a project in automotive design for crashworthiness.*

Although Kracker [1] identified LOF as the best-performing anomaly detection method in their application study, the approach exhibits a key weakness compared to the PCA-based method. Specifically, LOF requires the definition of a contamination estimate as a hyperparameter. According to Kracker the eigenvalue-weighted “soft PCA” [12] (equivalent to the Mahalanobis distance in principal component space) showed consistently strong performance and does not need an additional hyperparameter [1]. This makes it well suited for a series of crash simulations with a-priori unknown number of outliers. In the path sets considered here, however, the number of variants is much smaller than the number of voxels ($p << d$). When all non-zero principal components are kept, the inverse eigenvalue weighting normalizes the variance along each direction. Consequently, low-variance components, which may represent only small variant-specific deviations, contribute on a comparable scale to dominant deformation patterns. The resulting distance therefore loses its sensitivity to the magnitude of deviations in the original voxel space, reducing the selectivity of the anomaly detection between variants. Restricting the score to the first components could mitigate this effect but would introduce an additional hyperparameter and thus weaken the advantage of this method, as stated in [1]. To avoid any additional hyperparameters, the unweighted Euclidean distance in the PCA-space is used in this approach.

Guided by these findings, the anomaly detection in this paper employs a PCA based approach. The chosen anomaly detection in crash simulation data works in two steps as proposed in [1]. Within the first step, the raw FEM result data is projected onto a common, mesh-independent discretization space. This enables the comparison of solver outputs (e.g., displacements, strains, element failure flags) across model variants whose finite element (FE) meshes, node IDs, or element numbering differ due to modifications. According to latest research the voxel transformation method showed better performance in comparison to sphere grids in terms of computation efficiency and geometric precision [1]. Therefore, a part-wise voxel transformation was used in the anomaly detection procedure. In the FE model, nodes and elements are grouped into parts, each identified by a part identification number (PID). Typically, each part is assigned to one material definition.

The anomaly detection procedure is conducted part- and timestep-wise in an incremental manner along each variant sequence (see Figure 1) as described above. This means that each variant is compared against the set of predecessors for each part $q$, timestep $t_i$ and output variable $x$. Consequently, for each model $m$ the voxel transformed solver output data (for each model $m$ and voxel $j$) can be arranged in a matrix $\underline{\underline{X}}$ as follows:

$$\underline{\underline{X}}(q, t_i) = \begin{bmatrix} x_{m=1,j=1} & \cdots & x_{m=1,j=d} \\ \vdots & \ddots & \vdots \\ x_{m=p,j=1} & \cdots & x_{m=p,j=d} \end{bmatrix} (q, t_i) \in \mathbb{R}^{p \times d}$$

To improve the algorithm's efficiency, those columns or voxels in the matrix that contain 0 for all model variants 1–p are removed. This is particularly effective for plastic deformation and element failure.

While classical PCA centers the raw data around the global mean, a slightly adapted procedure has proven advantageous for this specific application. Since the objective is always to quantify deviations relative to the reference data, all samples are centered around variant $\mathrm{V}_0$ (index $m$=1). This ensures that the centering does not change from one candidate variant of the above-described process to the next, thereby improving the comparability of outlier scores across candidate variants. Especially for small datasets, this approach avoids situations in which a single strong outlier would shift the mean substantially. The centering is performed voxel-wise.

$$\hat{x}_{m,j} = x_{m,j} - x_{1,j} \text{ with } m = 1, \ldots, p;\ j = 1, \ldots, d$$

The inertia of a matrix [13], provides a practical metric to assess the influence of individual voxels on the outlier score result. It should be noted that the concept of inertia in academic literature conceptually assumes that the data are centered around the centroid, or respectively the mean [13], which is not case here. Nevertheless, the terms inertia of a column $\gamma_j^2$ for each voxel and total inertia of the matrix $\Gamma$ are used here.

$$\gamma_j^2 = \sum_{m=1}^{p} \hat{x}_{m,j}^2 \text{ with } j = 1, \ldots, d$$

$$\Gamma = \sum_{j=1}^{d} \gamma_j^2$$

The relative inertia $w_j$ provides a measure of the contribution of voxel $j$ to the total inertia and thus the outlier score result.

$$w_j = \frac{\gamma_j^2}{\Gamma}$$

The PCA for the centered matrix $\underline{\underline{\hat{X}}}$ is conducted via singular value decomposition (SVD).

$$\underline{\underline{\hat{X}}} = \underline{\underline{U}} \cdot \underline{\underline{S}} \cdot \left(\underline{\underline{V}}\right)^{\mathrm{T}}$$

The SVD algorithm from the python numpy library is used [14]. The data matrix can then be transformed to the principal component space by multiplying it with the right singular vector matrix $\underline{\underline{V}}$, also called projection matrix [13].

$$\underline{\underline{Z}} = \underline{\underline{\hat{X}}} \cdot \underline{\underline{V}} \in \mathbb{R}^{p \times d}$$

The outlier score of each variant *m* is computed via the Euclidean distance $\delta_m$ to variant 0 in principal component space. The distance along each axis given as the entries $z_{m,j}$ of the matrix $\underline{\underline{Z}}$.

$$\delta_m = \sqrt{\sum_{j=1}^{\mathrm{d}} {z_{m,j}}^2} \;\; \text{with } m = 1, \ldots, p$$

To compute the outlier score, the candidate’s distance $\delta_p$ is normalized by the mean distance of the path set (i.e. the set of predecessors), excluding the candidate itself.

$$\mathrm{OS}_p = \frac{\delta_p}{\mathrm{mean}(\delta_1, \delta_2, \ldots, \delta_{p-1})}$$

An $\mathrm{OS}_p$ of zero occurs only when the candidate’s distance $\delta_p$ is zero, meaning that its behavior is identical with respect to the considered output variable. To identify a variants part as anomalous, a threshold $t_{OS}$ for the OS must be defined. This condition can be formulated as:

$$\mathrm{OS}_p > t_{OS}$$

# 4 Application Study

To validate the proposed approach, it is applied to an exemplary practical use case. For this purpose, a single branch is extracted from a variant tree.

## 4.1 Initial Considerations

The model used for this case study is a sedan model in a sidecrash loadcase against a pole. This model was set up according to industry standards with respect to the relevant modelling details but is otherwise without relation to existing vehicles. A normal behavior and therefore any meaningful outlier assessment can only be established once more than two reference variants are available. Furthermore, in practical applications of the anomaly detection algorithm, a limited segment of a development project will be considered. To emulate such a segment within the development process, a reference set is generated starting with the initial model variant 0 by varying four parameters. Specifically, the three sheet thickness of the primary load-bearing components, namely the rocker, B-pillar, and roof frame reinforcement, as well as the barrier position, are varied by +/-10%. The barrier position is varied by rotation around the y-axis (i.e. direction of vehicle movement, see figure 4a) by +/-5°. A full factorial experimental design with two levels per parameter is employed, resulting in $2^4 = 16$ additional reference variants in addition to the initial model variant. Referring to the nomenclature used in the tree diagram, the additional configurations of the initial model variant 0(a) can be denoted as variants 0b, …, 0q.

Figure 2 shows the full test case, which consists of the reference variants 0a, …, 0q and three modified candidate variants 1, 1.1, 1.2. This configuration comprises two evolution stages (1 and 1.x) and two distinct sequences (1.1 and 1.2), enabling the examination of all structural aspects relevant for analyzing a development tree.

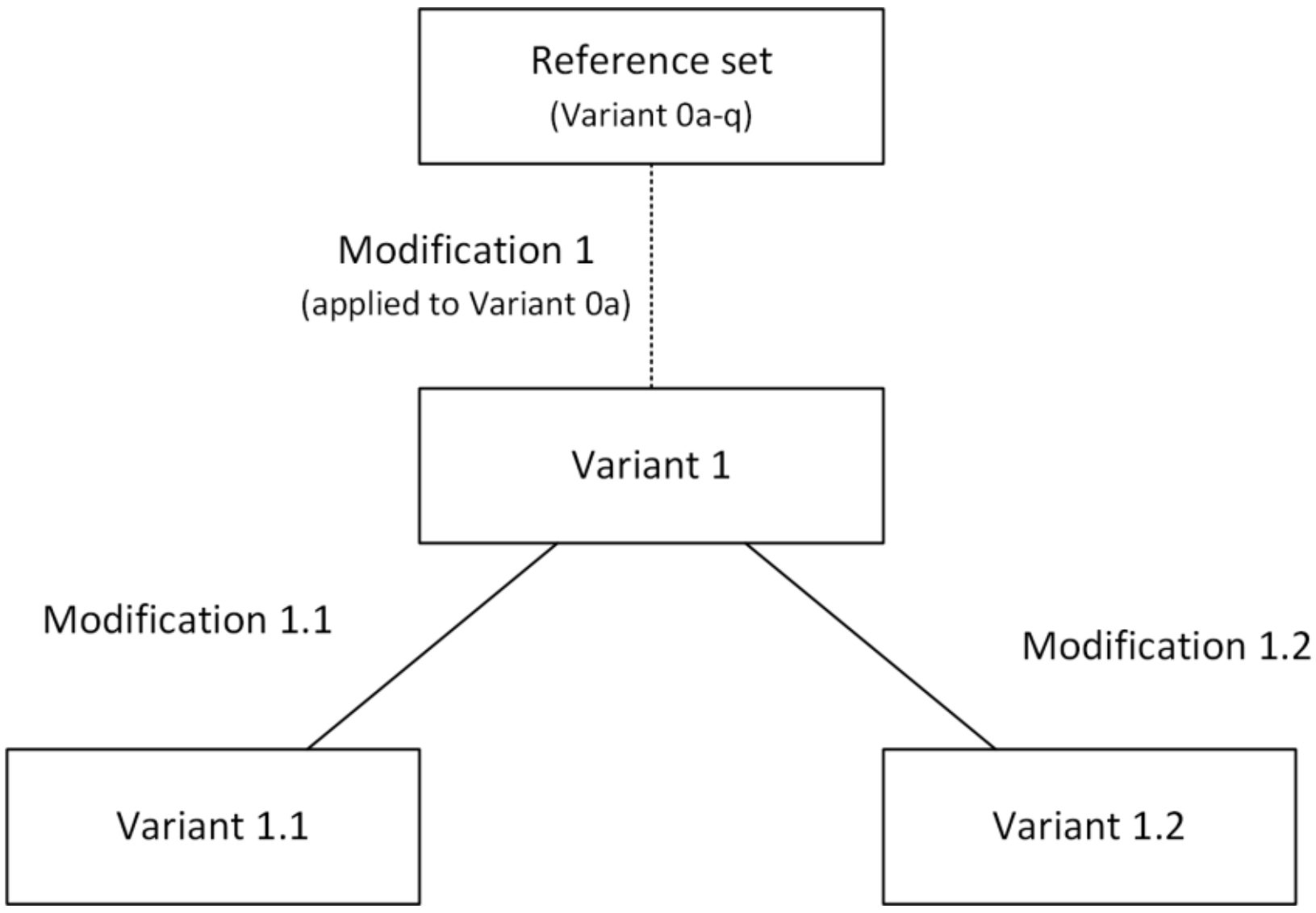

*Figure 2: Simplified design project scheme from industrial practice.*

Table 1 lists the set of candidate models used for this study. The result for each of these variants (starting from variant 1) is analyzed against its respective predecessors, e.g. variant 1.x is analyzed against the path set consisting of variant 1 and the reference variants 0a, ..., 0q.

*Table 1: List of the candidate variants for the anomaly detection procedure - referring to the tree diagram in Figure 3. Figures 3 and 4 show the applied modifications visually.*

| Variant | Modifications |
| --- | --- |
| **1** | Roof frame reinforcement: elongation beads added |
| **1.1** | Variant 1 + Rocker: sheet thickness x2 and two additional bulkheads |
| **1.2** | Variant 1 + Sheet thickness seat cross-member x1.5 |

Variant 1 is the successor of variant 0a, as Figure 2 shows. For better understanding, Figure 3 shows the elongation beads at the roof frame reinforcement, added as modification 1.

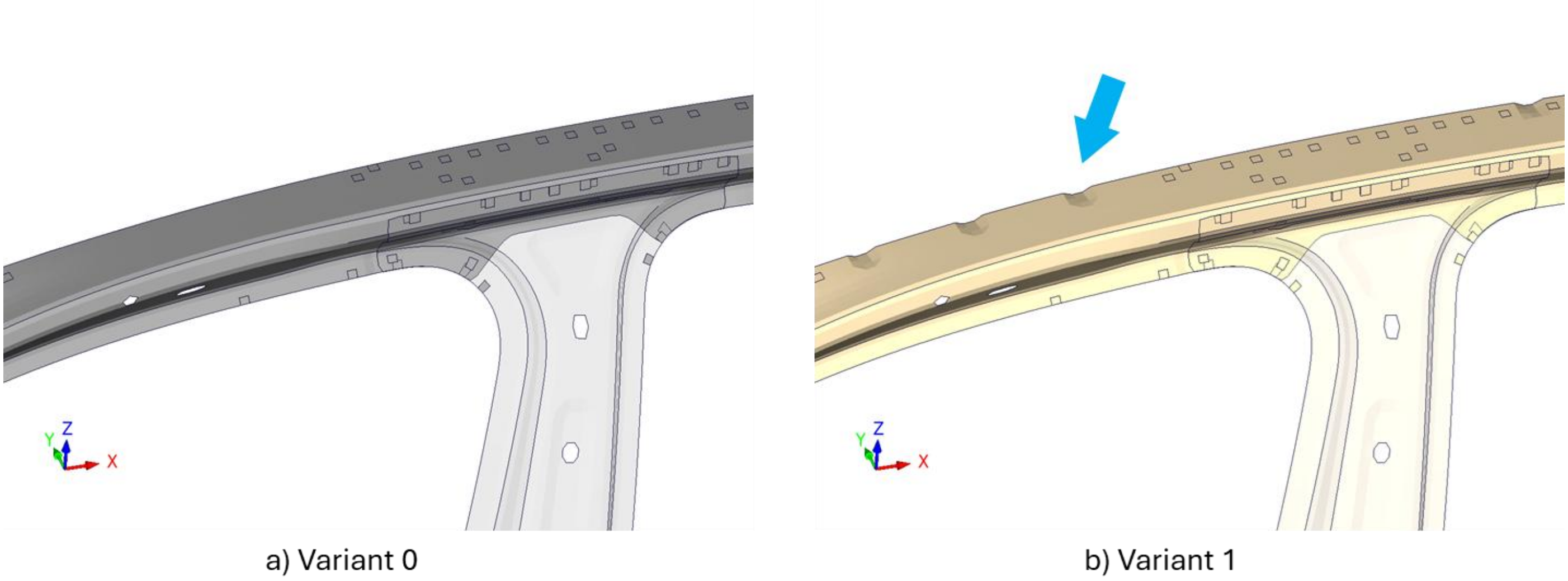

*Figure 3: Variant 1 (Figure b) is the successor of variant 0a (Figure a). It was modified by adding elongation beads at the roof frame reinforcement.*

Variant 1.1 is the successor of variant 1 and was modified by doubling the sheet thickness of the rocker and adding two bulkheads. For better understanding, the modified components are visualized in Figure 4.

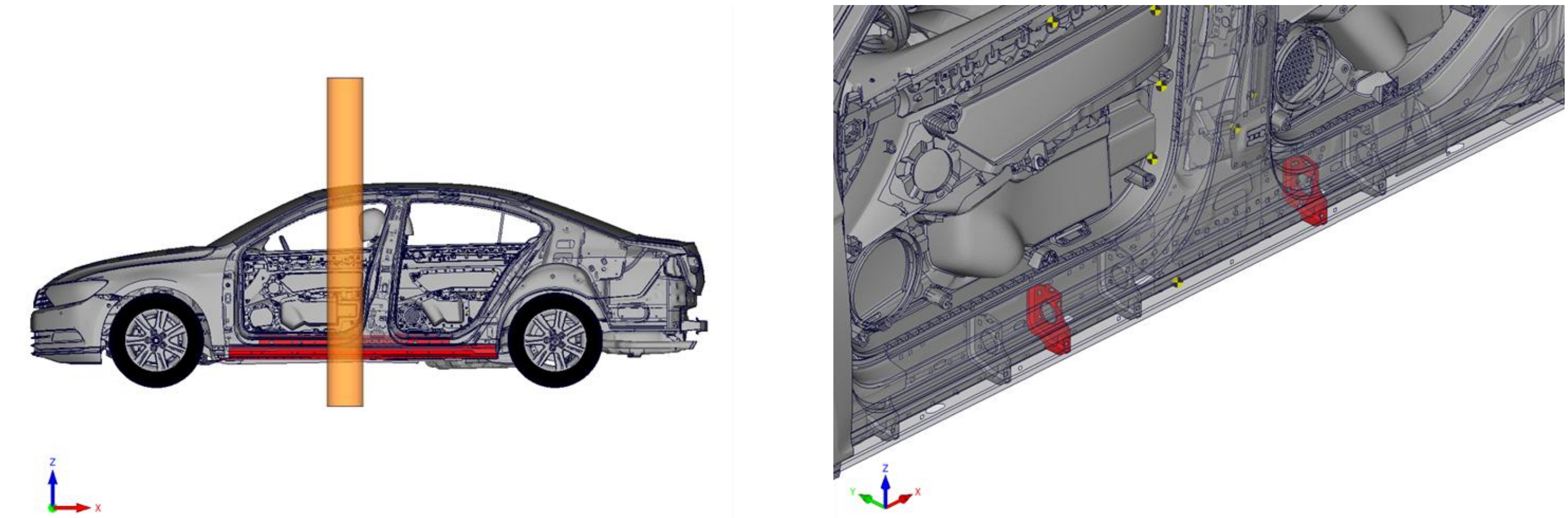

a) Full vehicle model with rocker highlighted in red

b) Detailed view of the two added bulkheads inside the rocker

*Figure 4: Visualization of the modified components of variant 1.1. The sheet thickness of the rocker, highlighted in red in Figure a) was doubled. Additionally, two bulkheads, highlighted in red in Figure b), were added.*

Variant 1.2 is a parallel successor of variant 1 and was modified by increasing the sheet thickness of the seat cross member by 50%. For better understanding, the modified component is visualized in Figure 5.

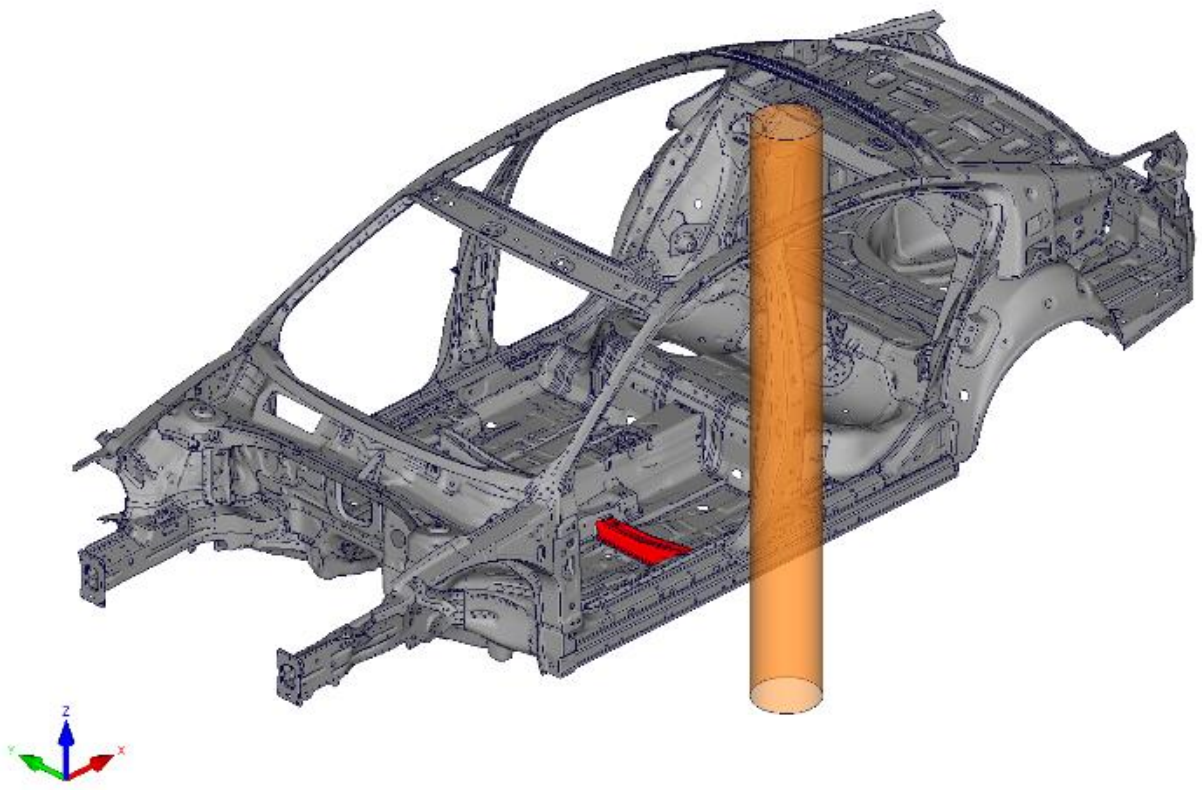

*Figure 5: In variant 1.2 the seat cross member (red) is modified by increasing the sheet thickness by 50%.*

Referring to the variant tree depicted in Figure 2, the anomaly detection workflow is applied three times with different candidates. Table 2 shows an overview of the candidate variants analyzed.

*Table 2: Specification of the datasets for the anomaly detection applying the method outlined in section 3 to the variant sequence visualized in Figure 2. The candidate variant is compared against the path set. In total three anomaly detection runs are applied.*

| Path set for anomaly detection | Candidate variant to check for anomalies |
| --- | --- |
| **Reference variants (0a, …, 0q)** | Variant 1 |
| **Reference variants (0a, …, 0q), variant 1** | Variant 1.1 |
| **Reference variants (0a, …, 0q), variant 1** | Variant 1.2 |

## 4.2 Results

To validate the results of the anomaly detection method, two different parts and output variables relevant to the pole side-impact load case are selected. In principle, the entire simulation history can be evaluated step-by-step. However, for assessing material failure and structural deformation, the final state of the model is decisive. Consequently, all results presented here, including both visualizations and numerical values, refer exclusively to the end state of the simulation.

### 4.2.1 Y-displacement rocker

Table 3 presents the dimensions of the data matrix $\underline{\underline{X}}$ and the results of the anomaly detection algorithm according to the computation scheme introduced in section 3 for y-displacements at the rocker.

*Table 3: Output parameters of the anomaly detection algorithm for y-displacement at the rocker.*

| **Variant** | $\boldsymbol{p}$ | $\boldsymbol{d}$ | $\mathbf{mean}(\boldsymbol{\delta_m})$ | $\boldsymbol{\delta_p}$ | $\mathbf{OS}$ |
|---|---|---|---|---|---|
| **1** Roof frame reinforcement: elongation beads added | 18 | 648 | 118 | 63 | 0.53 |
| **1.1** Variant 1 + Rocker: sheet thickness x2 and two additional bulkheads | 19 | 648 | 115 | 659 | 5.74 |
| **1.2** Variant 1 + Sheet thickness seat cross-member x1.5 | 19 | 648 | 115 | 98 | 0.85 |

For variant 1.1, the algorithm yields a high outlier score. This means that variant 1.1 exhibits a deviation from variant 0 that is 5.74 times larger than the mean deviation of its predecessor variants. This is consistent with the graphical representation of the simulation results as Figure 7 shows. Figure 6 shows the rocker in red and the location of the region under consideration at the full vehicle level. Given a threshold of $t_{OS} = 2$, for example, variant 1.1 would be reliably detected as an anomaly in the given dataset. This implies that an anomaly is present when the deviation of a candidate exceeds $t_{OS} = 2$ times the average deviation of the set of predecessors from variant 0. Variant 1.2 - with an OS of 0.85 - for comparison only shows a minimal reduction in intrusion, which confirms that the method distinguishes reliably between normal and outlier behavior.

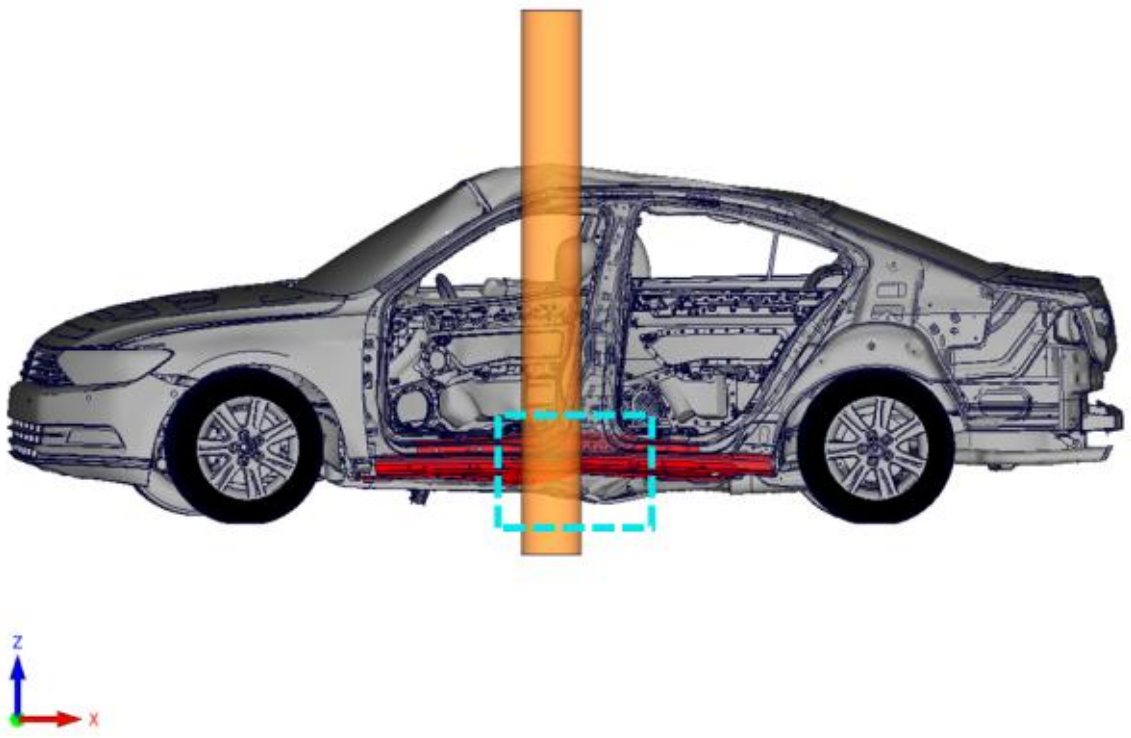

*Figure 6: This picture is for orientation purposes and shows which area of the vehicle is shown in detail below. The rocker is highlighted in red.*

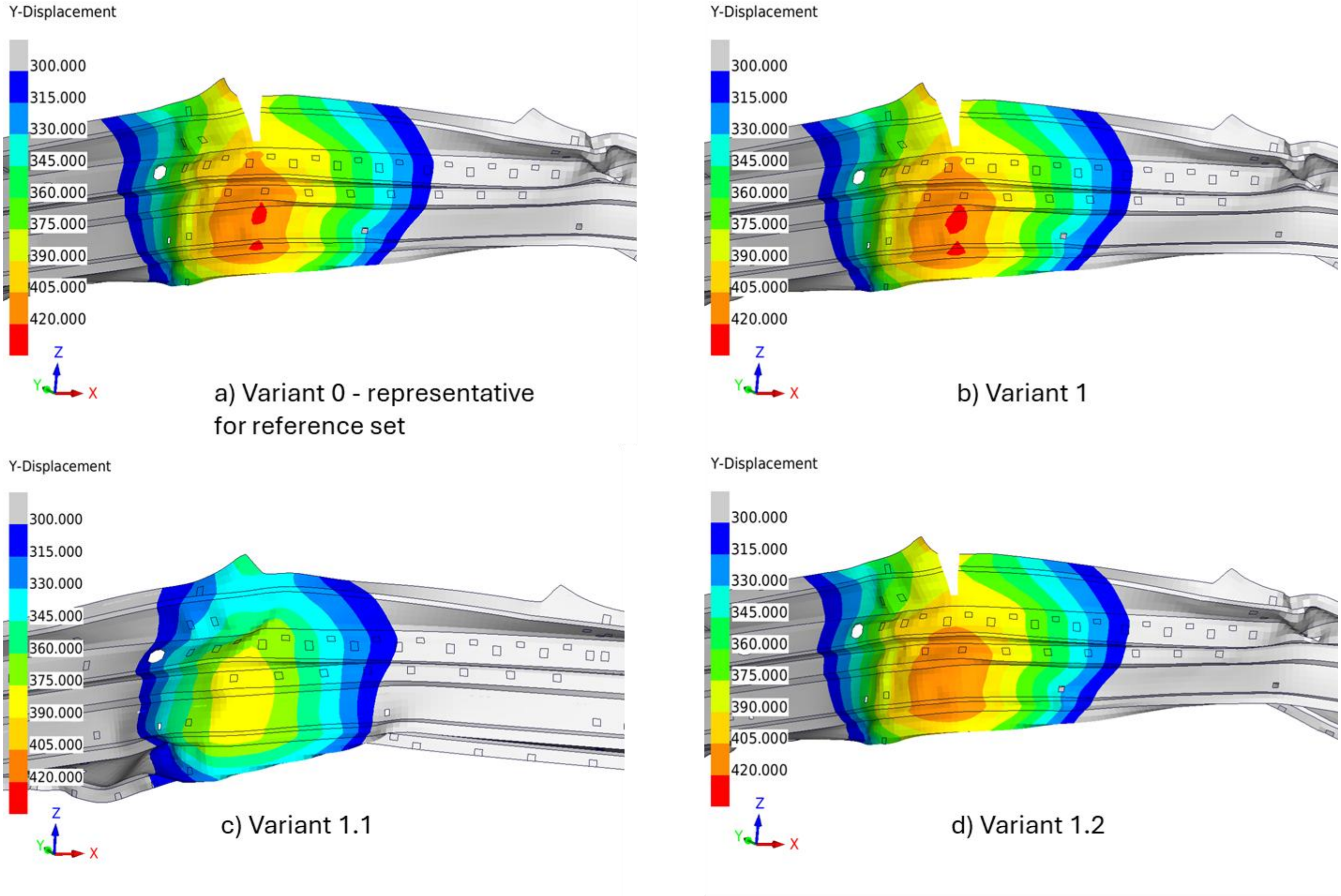

*Figure 7: Visualization of the intrusions at the rocker at the last step of the simulation result. Only Var. 1.1 does not show element failure and has much lower intrusion (in y-direction).*

The singular values from the analysis of the y-displacement at the rocker for the set of reference variants alone as well as for all three candidate variants are plotted in Figure 8. The first three component’s share of explained variance is at least 68% for all evaluations. While the singular values for candidate variants 1 and 1.2 show only minor deviations compared to the reference variants only, the dominance of the first three principal components increases for candidate variant 1.1.

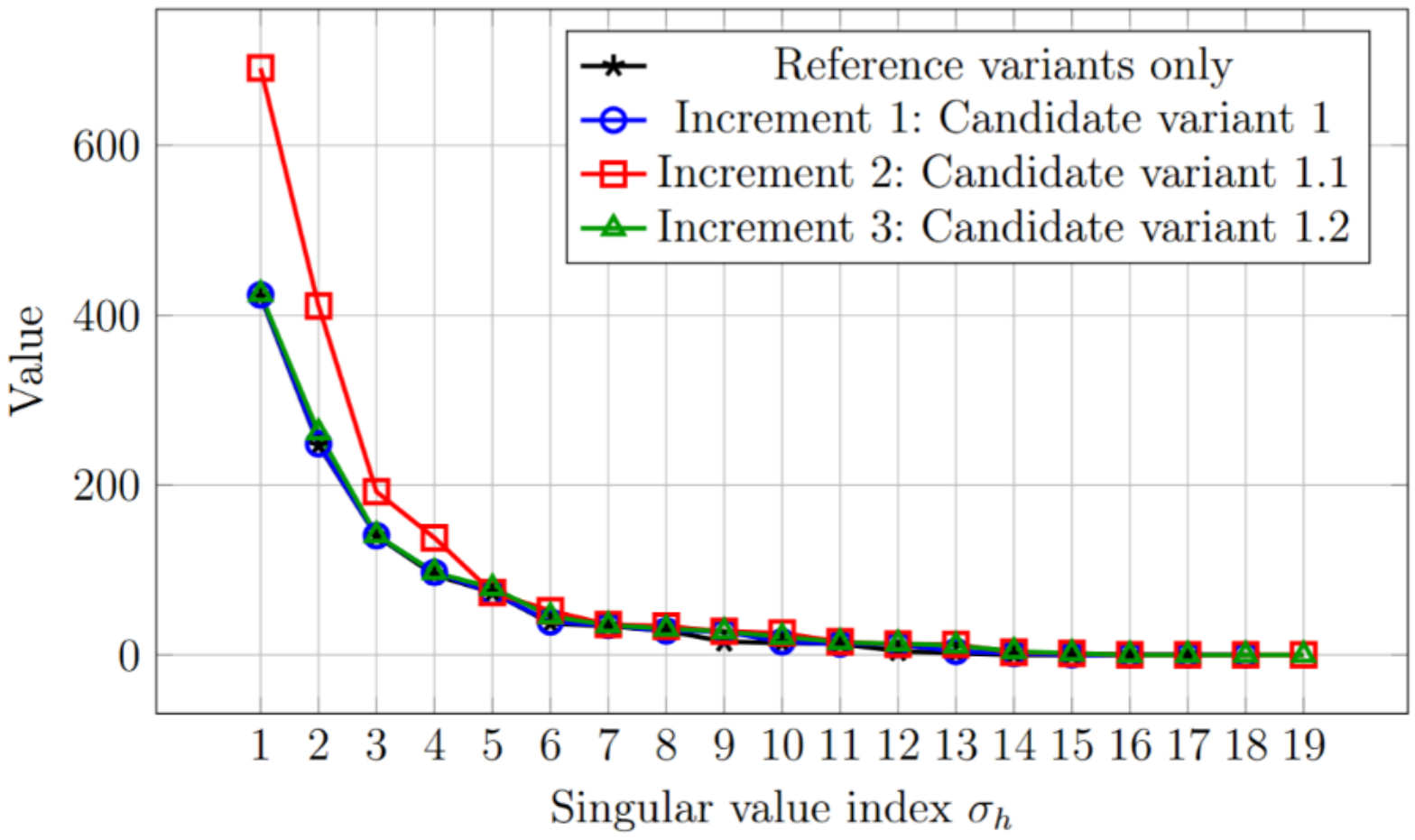

*Figure 8: Singular values for the reference set alone as well as for the candidate variants 1, 1.1, 1.2 for the y-displacements at the rocker. The singular values for the candidate variants 1 and 1.2 show only minor deviations compared to the reference variants only.*

The relative inertia $w_j$ introduced above allows the contribution of individual voxels to the outlier score to be quantified. Figure 9a) shows the voxel-wise distribution of the y-displacements at the rocker for candidate variant 1.1, visualized by displaying the value in the voxel grid. This representation allows a more precise assessment, particularly for large components, of whether the observed anomaly is local or global and identifies the region in which the behavioral deviation relevant to the outlier score occurs. The graphic in Figure 9a) reveals one large zone with a high relative inertia directly at the impact point in the center of the rocker and one large zone with increased inertia at the right side of the rocker. Another small peak can be seen at the bottom left edge of the rocker.

For comparison variants 0, 1, 1.1, 1.2 (from top to bottom in respective order) are shown in Figure 9b) in full view. Comparing Figure 9a) to the visualization of the relative inertia $w_j$ of variant 1.1, it is clearly visible that the voxels in the central region of the component exhibit the largest scatter and, consequently, a large zone with high relative inertia. The second large zone with increased inertia at the right side of the rocker can be explained by buckling, which is present in all variants except variant 1.1.

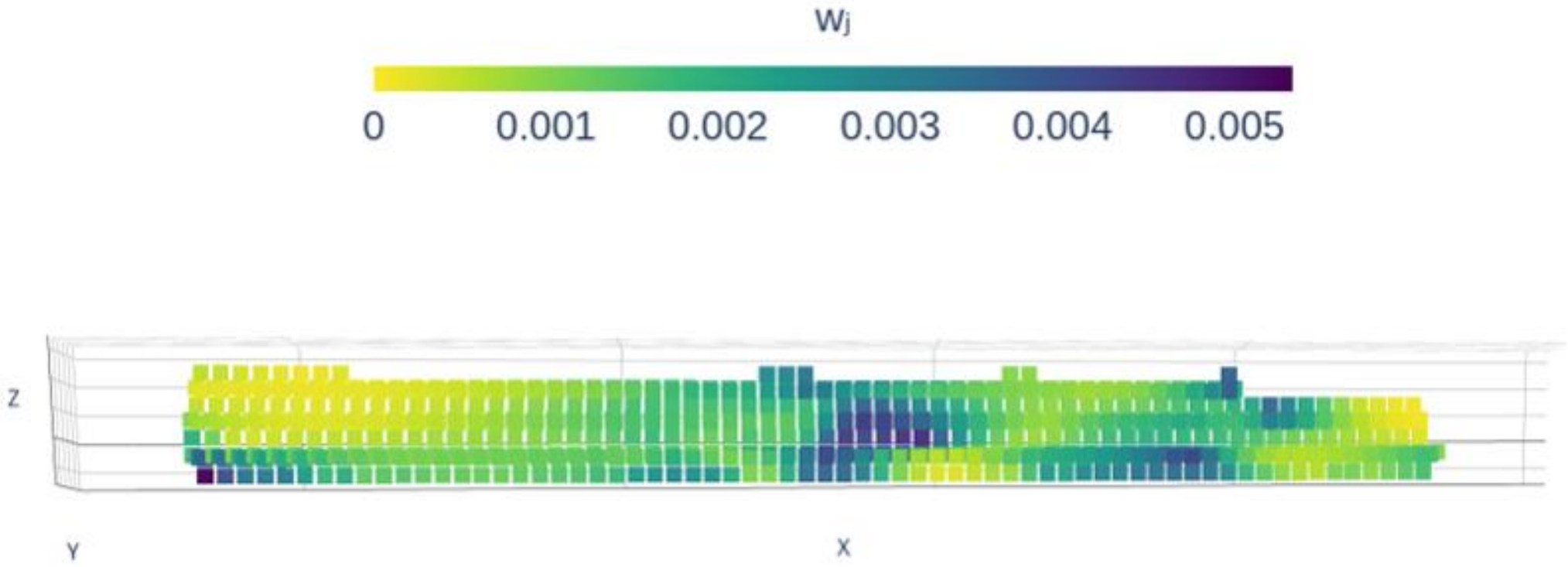

a) Mapping of the relative inertia $w_j$ onto the voxel grid of the rocker for y-displacement result data for the candidate variant 1.1 respectively that shows the highest OS.

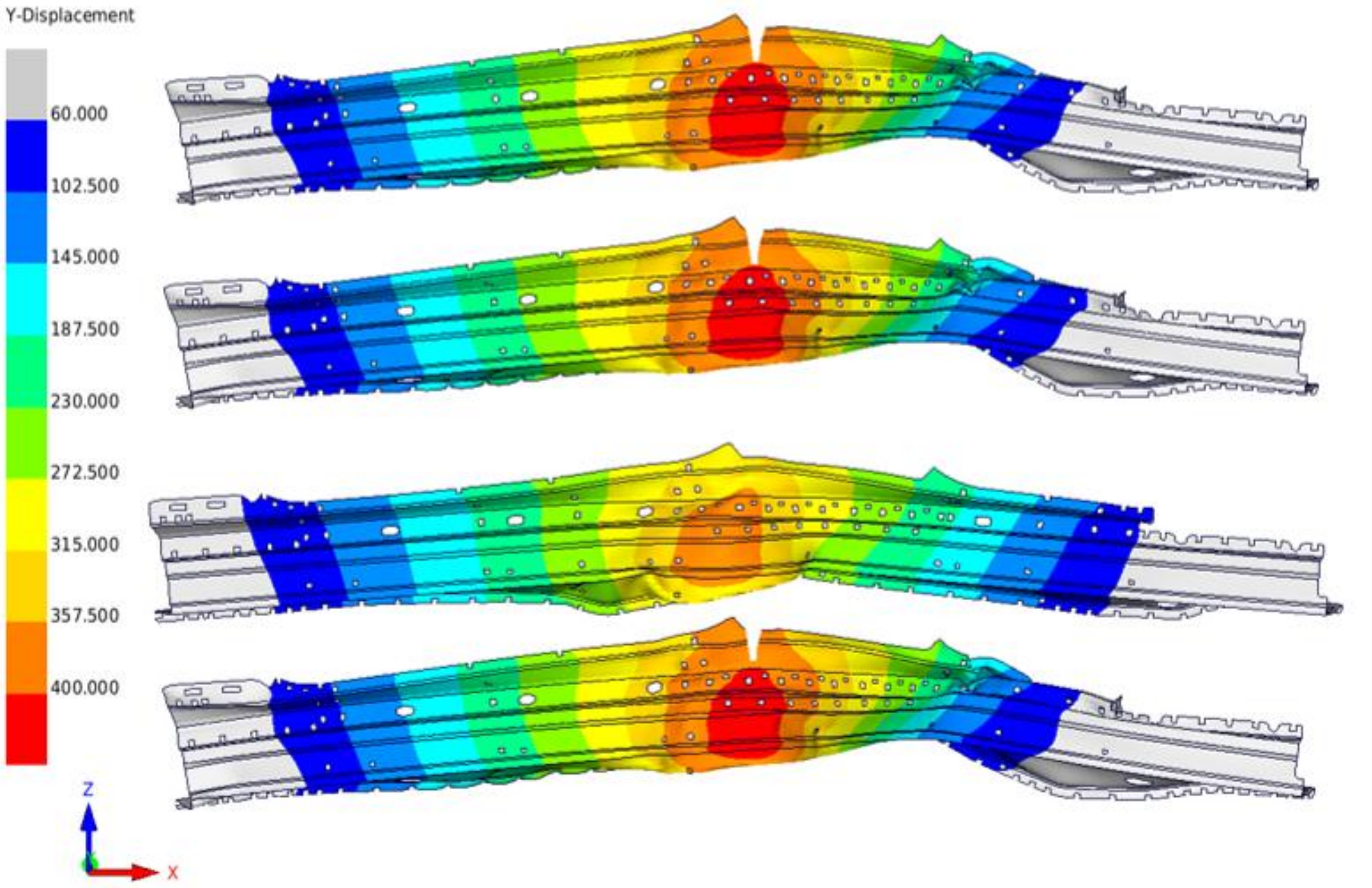

b) Full view of the deformed rocker for comparison with the relative inertia visualization given in Subfigure a). Variants 0,1,1.1,1.2 are shown from top to bottom in the respective order.

*Figure 9: Mapping of the relative inertia $w_j$ onto the voxel grid of the rocker for y-displacement result data for candidate variant 1.1, which shows the highest OS.*

### 4.2.2 Element failure roof frame reinforcement

Table 4 presents the dimensions of the data matrix $\underline{\underline{X}}$ and the results of the anomaly detection algorithm according to the computation scheme introduced in section 3 for element failure at the roof frame reinforcement.

*Table 4: Output parameters of the anomaly detection algorithm for element failure at the roof frame reinforcement.*

| **Variant** | $\boldsymbol{p}$ | $\boldsymbol{d}$ | $\mathbf{mean}(\boldsymbol{\delta_m})$ | $\boldsymbol{\delta_p}$ | $\mathbf{OS}$ |
| --- | --- | --- | --- | --- | --- |
| **1** Roof frame reinforcement: elongation beads added | 18 | 2 | 0.15 | 0.31 | 2.13 |
| **1.1** Variant 1 + Rocker: sheet thickness x2 and two additional bulkheads | 19 | 2 | 0.16 | 0.31 | 2 |
| **1.2** Variant 1 + Sheet thickness seat cross-member x1.5 | 19 | 2 | 0.16 | 0.31 | 2 |

The anomaly detection algorithm indicates a slightly increased outlier score for variant 1. Figure 10 shows the roof frame in red and the location of the region under consideration at the full vehicle level. The graphical representation given in Figure 11 shows that element failure is prevented in all three variants. The first occurrence of behavior that deviates from variant 0 is highlighted by the increased outlier score and therefore reflects the expected trend according to the incremental approach. In this case a threshold value $t_{OS} = 2$ would only classify the first occurrence of totally prevented element failure as an outlier.

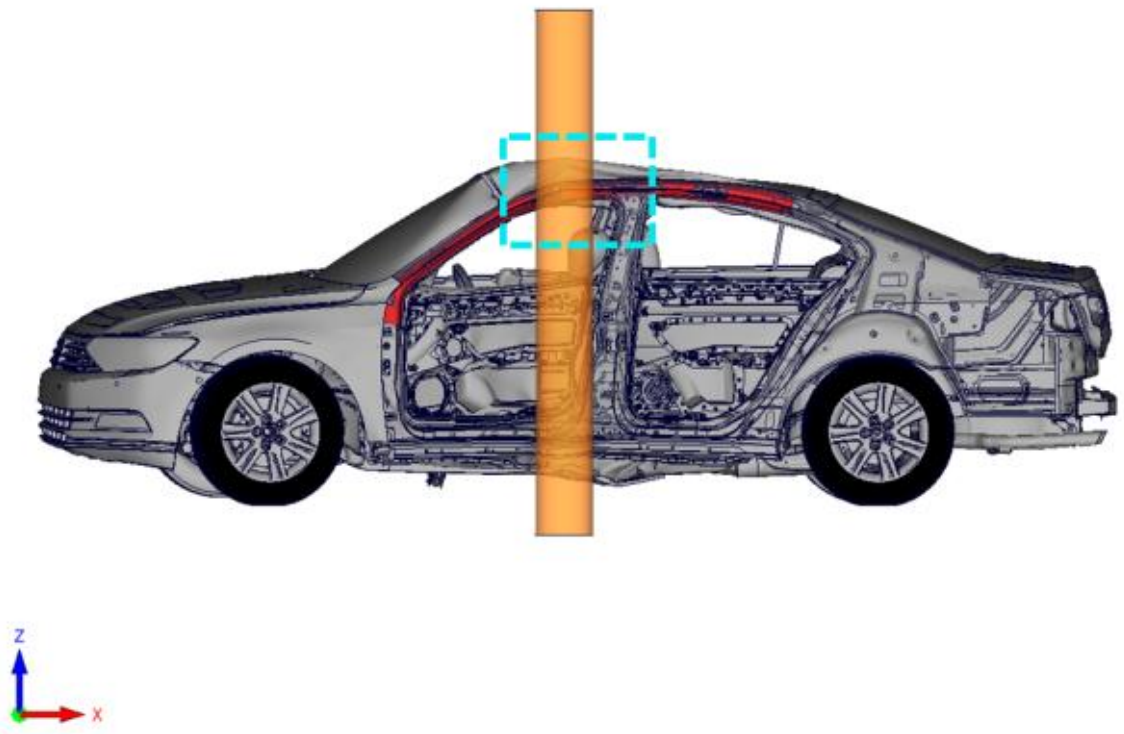

*Figure 10: This picture is for orientation purposes and shows which area of the vehicle is shown in detail below.*

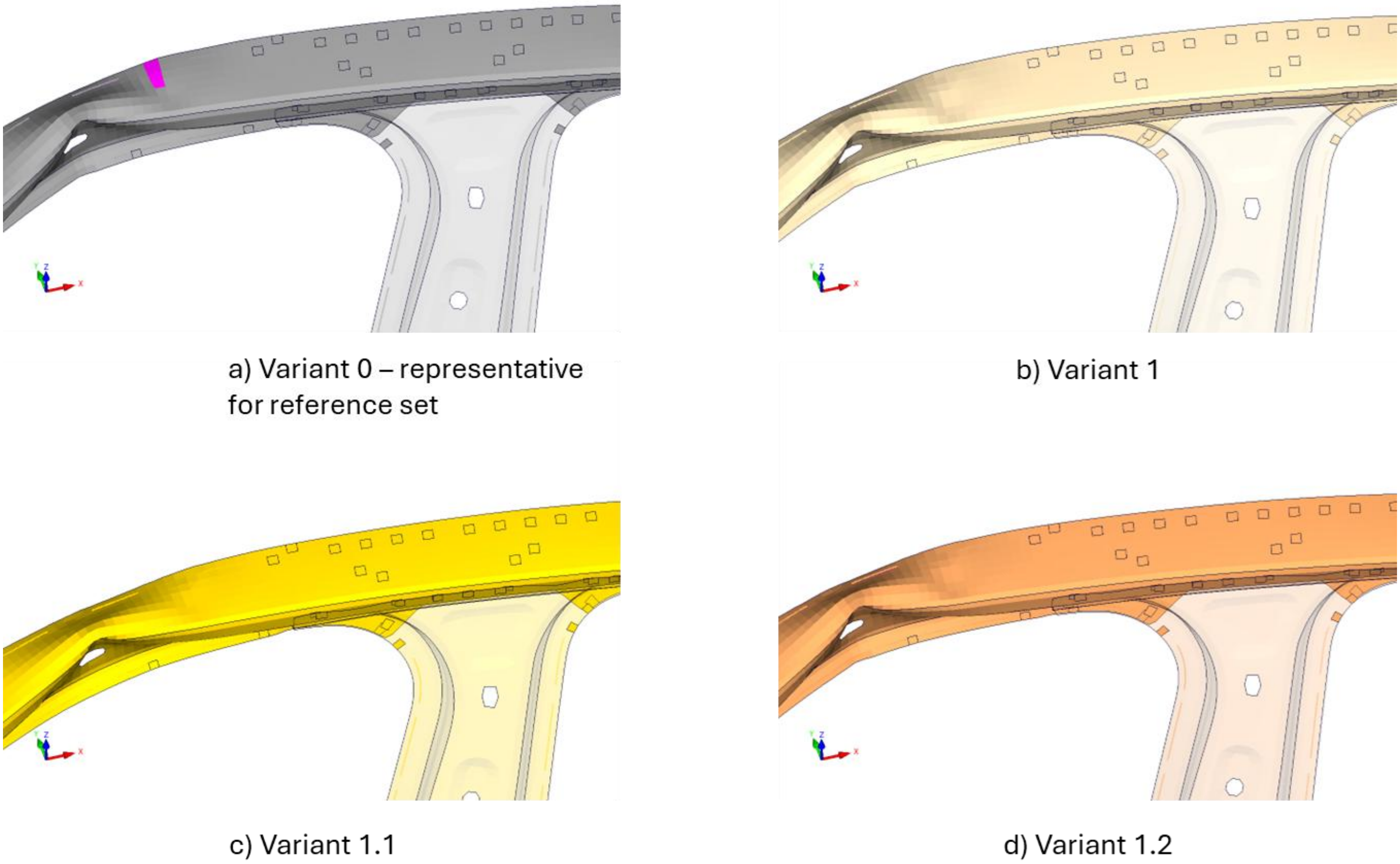

*Figure 11: Visualization of the element failure (in magenta) at the roof frame reinforcement at the last step of the simulation result. Only variant 0 (Figure a) shows element failure.*

The singular values for element failure at the roof frame reinforcement for all three variants are given in Table 5. Only two singular values exist for this example, since only two voxels contain values $\neq 0$ for the given part. This reduces the singular values and thus the matrix $\underline{\underline{S}}$ to a $2 \times 2$ matrix. For the sake of completeness, the singular values for the failure of individual elements in the roof frame reinforcement are shown in Table 5 for all three variants. In this example, due to the highly localized nature of the effect, reducing the dimensions may not yield any benefits.

*Table 5: Singular values for candidate variants 1, 1.1, 1.2 for element failure at the roof frame reinforcement.*

| | $\boldsymbol{\sigma_1}$ | $\boldsymbol{\sigma_2}$ |
|---|---|---|
| **Variant 1** | 0.701 | 0.029 |
| **Variant 1.1** | 0.799 | 0.029 |
| **Variant 1.2** | 0.799 | 0.029 |

### 4.2.3 Permutation

A permutation of the analyzed dataset was conducted according to the scheme given in Table 6. It highlights the order dependence of the incremental procedure. The results serve both to illustrate this effect and to validate the functionality of the proposed method. Firstly, variant 1.1 is swapped with variant 1 in the processing sequence, respectively within the variant tree in Figure 2.

*Table 6: Specification of the datasets for the anomaly detection runs, one for each candidate variant. The candidate variant is compared against the path set. For the permutation study variant 1.1 is swapped with Variant 1 in the processing sequence according to the variant tree in Figure 2.*

| Path set for anomaly detection | Candidate variant to check for anomalies |
| --- | --- |
| **Reference variants (0a, …, 0q)** | Variant 1.1 |
| **Reference variants (0a, …, 0q), Variant 1.1** | Variant 1 |
| **Reference variants (0a, …, 0q), Variant 1.1** | Variant 1.2 |

Variant 1.1 exhibits a slightly reduced outlier score (OS), as Table 7 shows (5.6 compared to 5.74 prior). This effect arises because the modified path set for variant 1.1 (now excluding Variant 1) shows an increased value for $\mathrm{mean}(\delta_m)$ (118 compared to 115 prior) which means an increased scatter, while the distance to the fixed variant 0 remains unchanged by definition. For the subsequent candidate variants, both variant 1 and variant 1.2 display notably lower OS values. This behavior is consistent with expectations. Variant 1.1 is a strong outlier within the path sets of variants 1 and 1.2, thereby increasing $\mathrm{mean}(\delta_m)$ and reducing the relative deviation of the remaining variants.

*Table 7: Output parameters of the anomaly detection algorithm for y-displacements at the rocker. Variant 1.1 is swapped with Variant 1 in the processing sequence according to the variant tree in Figure 2.*

| Variant | $\mathbf{mean}(\boldsymbol{\delta}_m)$ | $\boldsymbol{\delta}_p$ | $\mathbf{OS}$ |
| --- | --- | --- | --- |
| **1.1** Variant 1 + Rocker: sheet thickness x2 and two additional bulkheads | 118 | 659 | 5.6 |
| **1** Roof frame reinforcement: elongation beads added | 148 | 63 | 0.43 |
| **1.2** Variant 1 + Sheet thickness seat cross-member x1.5 | 148 | 98 | 0.66 |

Consistent with the observations reported in section 4.2.2, a higher outlier score of the first occurrence of prevented element failure can be observed also for the modified processing sequence considering the roof frame, as shown in Table 8.

*Table 8: Output parameters of the anomaly detection algorithm for element failure at the roof frame reinforcement. Variant 1.1 is swapped with Variant 1 in the processing sequence according to the variant tree in Figure 2.*

| Variant | $\mathbf{mean}(\boldsymbol{\delta}_m)$ | $\boldsymbol{\delta}_p$ | $\mathbf{OS}$ |
| --- | --- | --- | --- |
| **1.1** Variant 1 + Rocker: sheet thickness x2 and two additional bulkheads | 0.15 | 0.31 | 2.13 |
| **1** Roof frame reinforcement: elongation beads added | 0.16 | 0.31 | 2 |
| **1.2** Variant 1 + Sheet thickness seat cross-member x1.5 | 0.16 | 0.31 | 2 |

# 5 Discussion

The results of the application study demonstrate that the proposed incremental anomaly detection framework is effective for analyzing continuously evolving crash simulation datasets. Overall, this new PCA-based method produces plausible results, even when only a very limited number of reference simulations is available in early project phases. This characteristic directly addresses the typical ramp-up problem with the application of data driven methods, when only small datasets exist at the beginning of the design process.

For nodal displacements, the outlier scores agree well with visual inspection of the deformation patterns. While this confirms the plausibility of the approach, no conclusions regarding a generalizable threshold to detect anomalies fully automatically can be made yet based on this single study. Whether a single global value can robustly separate normal and outlying behavior across different vehicles or load cases remains open.

In comparison to the nodal displacement example, the outlier score for element failure behaves less distinctly. Since in most cases only a few elements of a component fail, it might also make sense to examine this output variable for anomalies not using the PCA algorithm, but rather by performing a direct element-by-element comparison between the variants with a manageable amount of computation effort.

The permutation study demonstrates that the proposed method reliably identifies anomalies even when the dataset order is changed. For the nodal displacements, variant 1.1 is consistently detected as an outlier by the proposed algorithm, yielding an OS of over four, which is two times the threshold value $t_{OS}$. For element failure, the anomaly detection procedure systematically assigns the highest OS to the first occurrence of the change in behavior within each sequence. This confirms that the method remains robust to permutations of the dataset and retains its intended detection characteristics.

While the present study demonstrates that the proposed PCA-based framework provides robust outlier detection for small variant sets, future work should examine its scalability to larger datasets. In the future, it may be necessary to exclude variants that show an anomaly from the population in order to prevent an undesirable distortion of the subspace or anomaly threshold computed via SVD. This option could be made available to the user via a dialog box.

Furthermore, as variant trees become longer and more branched, the number of models increases, yet the reference behavior remains fixed due to the centering strategy. From an evolutionary perspective, in which structural modifications accumulate along a development branch, a gradual shift in the reference behavior may be desirable. Such a shift can prevent the situation in which a major design modification causes all subsequent variants to be classified as outliers. Currently, the only quantity in the scoring procedure that can adapt to such shifts is the mean distance of the path set, leaving open questions regarding the limits of the approach and whether adjustments to the scoring mechanism are required for large, heterogeneous datasets. Such investigations will be essential to integrate the method into full-scale industrial development processes.